\pdfoutput=1
\documentclass[aps, prx, superscriptaddress, reprint, floatfix]{revtex4-2}

\usepackage{graphicx}
\usepackage[colorlinks = true, linkcolor=teal, citecolor=teal, urlcolor  = teal]{hyperref}
\usepackage{algorithm}
\usepackage{algpseudocode}
\usepackage{amsmath}
\usepackage{amssymb}
\usepackage{color}
\usepackage{physics}
\usepackage{tikz}
\usepackage{booktabs}
\usepackage{times}

\usepackage[capitalize]{cleveref}

\usetikzlibrary{shapes.geometric}
\usepackage{amsfonts}
\usepackage{relsize}

\usepackage{enumerate}
\usepackage{amsthm}
\usepackage{orcidlink}

\crefname{equation}{Eq.}{equations}
\crefname{section}{Sec.}{sections}
\crefname{figure}{Fig.}{figures}
\crefname{appendix}{Appendix}{appendices}
\crefname{table}{Table}{tables}

\theoremstyle{plain}

\AfterEndEnvironment{theorem}{\noindent\ignorespaces}
\AfterEndEnvironment{lemma}{\noindent\ignorespaces}
\AfterEndEnvironment{corollary}{\noindent\ignorespaces}

\begin{document}

\title{Generalized Hierarchical Block Encoding for Matrix Product State Compression of Arbitrary-Dimensional Data}
\author{Max G. Richter}
\thanks{These authors contributed equally: \\ Max G. Richter, Myron Theocharakis, Alan Piovesana}
\author{Myron Theocharakis}
\author{Alan Piovesana}
\affiliation{Technical University of Munich, Munich, Germany}
\affiliation{Ludwig-Maximilians-Universität München, Munich, Germany}

\author{Aaron Sander\,\orcidlink{0009-0007-9166-6113}}
\affiliation{Technical University of Munich, Munich, Germany}

\date{\today}

\begin{abstract}
Scientific imaging and simulation produce arrays that are large, multi-dimensional and costly to store, and the redundancy worth exploiting runs across all of their axes at once. Quantum-inspired methods such as matrix product states (MPS) are emerging as compressors for such data, but the existing MPS encodings inherit a restrictive geometry from their origin in quantum physics, typically requiring power-of-two dimensions. Real measurements rarely have such dimensions and must be padded before they can be compressed this way, which wastes much of what the method saves. Here we overcome this restriction and introduce the Generalized Hierarchical Block Encoding (G-HBE), which factorizes each axis into primes and assembles a balanced hierarchy of blocks, mapping an array of any shape and any number of axes onto an MPS. We benchmark it on 2D, 3D and 4D magnetic resonance data against classical compressors. Compressing a four-dimensional fMRI image as a single tensor reaches compression ratio $21.6$ at matched image quality, against $3.1$ when the same block is compressed volume by volume, and the gain grows with each axis kept whole. G-HBE passes zfp on all three datasets and SZ3 on the four-dimensional series, while trailing JPEG 2000 in two dimensions and TTHRESH in three and four, at compression ratio $100$ by $0.09$ in structural similarity in three dimensions and by $0.05$ in four, so that the gap nearly halves with the added axis. Quantum-inspired compression therefore becomes available to data of any shape with G-HBE, and the advantage grows with every axis that is in the data.
\end{abstract}

\maketitle

\section{Introduction}

The ever-increasing volume of high-dimensional data in scientific domains, particularly in medical imaging, demands compression methods that balance high compression ratios with minimal information loss. Tensor network techniques, and in particular Matrix Product States (MPS) \cite{Cirac_2021,Hastings_2007}, offer a structured way to capture multi-way correlations and represent large arrays compactly. However, previous quantum-inspired MPS-based image compression schemes \cite{Latorre2005} typically require input sizes of the form $2^n\times2^n$, limiting their applicability to arbitrary datasets.

We introduce a \emph{Generalized Hierarchical Block Encoding (G-HBE)} that overcomes these restrictions by (1) prime-factorizing each tensor dimension, (2) grouping factors into a uniform hierarchy of composite blocks, and (3) re-indexing the data into qudit labels suitable for MPS decomposition.  This scheme supports arbitrary $N$-dimensional arrays and, when combined with successive singular-value truncation of the MPS bonds, yields a flexible, tunable compression framework.

We benchmark G-HBE on diverse data types, including 2D MRI volume slices, full 3D MRI volumes, and 4D fMRI time series, and demonstrate that higher-dimensional inputs achieve better quality-compression trade-offs across different metrics such as the structural similarity index (SSIM), peak signal-to-noise ratio (PSNR) and fidelity at comparable compression ratios.  This suggests that exploiting multi-dimensional structures via G-HBE improves the quality-compression trade-off as the input dimension increases, above a compression ratio of about four. The three datasets differ in modality as well as in dimension.

Our key contributions in this work are:
\begin{itemize}
  \item A generalized encoding scheme for arbitrarily-sized $N$-dimensional data, extending hierarchical real-ket encodings beyond $2^n\times2^n$ images.
  \item Empirical validation on medical imaging, showing higher SSIM and PSNR at a fixed on-disk compression ratio when the same volume is encoded in 3D and as a 2D slice.
\end{itemize}

Most widely used classical image compression methods rely on transform-based standards such as JPEG 2000, which achieve lossy compression with controllable quality through wavelet transforms \cite{skodras2001jpeg2000}. In addition, modern deep learning-based approaches, including autoencoders and generative models, have been developed to learn spatial features directly, but these typically require extensive labeled training data and substantial computational resources \cite{mentzer2018conditional,liu2020deepmedical}. \Cref{sec:m1} compares against JPEG 2000, zfp \cite{lindstrom2014zfp}, SZ3 \cite{liang2023sz3} and TTHRESH \cite{ballester2020tthresh} on the same data.
Tensor networks and quantum-inspired algorithms, widely used in quantum many-body physics, are increasingly gaining attention for classical applications. To represent classical data such as images on a quantum computer, quantum image representation (QIR) frameworks encode classical images into qubit registers using schemes such as FRQI \cite{FRQI}, NEQR \cite{NEQR}, and GQIR \cite{GQIR}, which extend support to arbitrary image heights and widths. These methods were developed to efficiently represent and load image data onto quantum hardware \cite{Jobst_Shen_Riofrio_Shishenina_Pollmann_2024a}, and quantum image compression aims to reduce the quantum resources required for this task. Quantum-inspired methods for classical (image) compression have received comparatively little attention \cite{Latorre2005, allegra_2026}. One notable approach is the real-ket hierarchical encoding of \(2^n \times 2^n\) images into multi-qudit states \cite{Latorre2005}, which can be converted into matrix product state (MPS) form and truncated for compression. However, this approach assumes power-of-two dimensions or requires padding or resizing, which limits its applicability to real-world datasets. 
In this work, we extend the latter concept with G-HBE and apply it to compression tasks such as medical images. Our method compresses classical datasets and (i) supports arbitrary dimensions without padding (one element of padding when an axis length is prime), (ii) preserves multi-dimensional correlations through a balanced block hierarchy, and (iii) feeds the re-indexed array into an MPS that can be truncated on a classical computer.

\section{Background}
\subsection{Real ket encoding of square images}
\label{sec:real_ket}
In the article \cite{Latorre2005}, the author presents a method to encode a $2^n \times 2^n$ image into a quantum state.
Grayscale images with that size can be represented by a real matrix $\mathbb{R}^{2^n \times 2^n}$, which in turn can be encoded as a real-valued quantum state $\ket{\psi} \in \mathbb{R}^{2^{2n}}$. This encoding is achieved by representing the image's pixel values in a hierarchical, block-structured manner. Each block represents a set of pixels, and the quantum state is constructed by recursively defining larger blocks from smaller ones. The following picture represents such an encoding mechanism.

\begin{figure}[h!]
    \centering
    \begin{tikzpicture}

    \draw[very thick] (0,0) -- (0,4);
    \draw[very thick] (2,0) -- (2,4);
    \draw[very thick] (4,0) -- (4,4);
    \draw[very thick] (0,0) -- (4,0);
    \draw[very thick] (0,2) -- (4,2);
    \draw[very thick] (0,4) -- (4,4);

    \draw[step=1cm,blue , very thin] (0,0) grid (4,4);
    \node at (0.5,3.5) {\fontsize{8}{22} \selectfont$i_2=0$};
    \node at (1.5,3.5) {\fontsize{8}{22} \selectfont$i_2=1$};
    \node at (0.5,2.5) {\fontsize{8}{22} \selectfont$i_2=2$};
    \node at (1.5,2.5) {\fontsize{8}{22} \selectfont$i_2=3$};

    \node at (2.5,3.5) {\fontsize{8}{22} \selectfont$i_2=0$};
    \node at (3.5,3.5) {\fontsize{8}{22} \selectfont$i_2=1$};
    \node at (2.5,2.5) {\fontsize{8}{22} \selectfont$i_2=2$};
    \node at (3.5,2.5) {\fontsize{8}{22} \selectfont$i_2=3$};

    \node at (0.5,1.5) {\fontsize{8}{22} \selectfont$i_2=0$};
    \node at (1.5,1.5) {\fontsize{8}{22} \selectfont$i_2=1$};
    \node at (0.5,0.5) {\fontsize{8}{22} \selectfont$i_2=2$};
    \node at (1.5,0.5) {\fontsize{8}{22} \selectfont$i_2=3$};

    \node at (2.5,1.5) {\fontsize{8}{22} \selectfont$i_2=0$};
    \node at (3.5,1.5) {\fontsize{8}{22} \selectfont$i_2=1$};
    \node at (2.5,0.5) {\fontsize{8}{22} \selectfont$i_2=2$};
    \node at (3.5,0.5) {\fontsize{8}{22} \selectfont$i_2=3$};

    \node[fill = white] at (1,3) {\fontsize{12}{22} \selectfont $i_1=0$};
    \node[fill = white] at (3,3) {\fontsize{12}{22} \selectfont $i_1=1$};
    \node[fill = white] at (1,1) {\fontsize{12}{22} \selectfont $i_1=2$};
    \node[fill = white] at (3,1) {\fontsize{12}{22} \selectfont $i_1=3$};
\end{tikzpicture}
    \caption{Hierarchical block structure for quantum state encoding of an image.}
    \label{fig:square_encoding}
\end{figure}
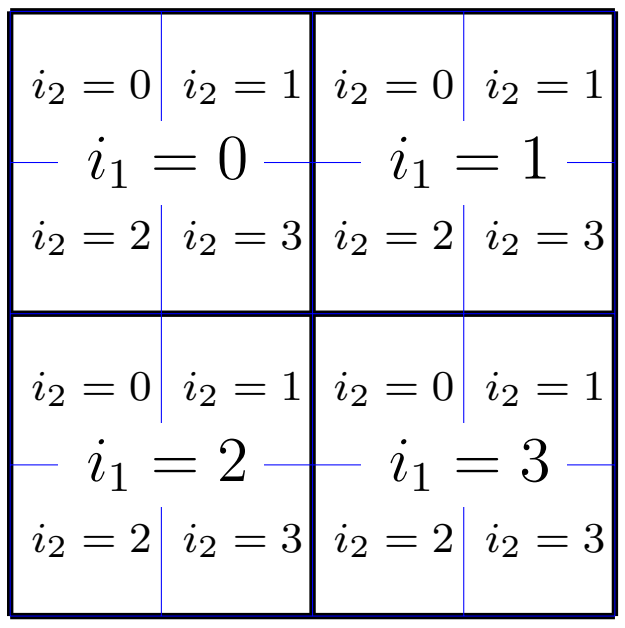

The quantum state of an image with that encoding is expressed as
\begin{equation}
|\psi_{2^n \times 2^n}\rangle = \sum_{i_1, \dots, i_n = 0}^{3} c_{i_1, \dots, i_n} |i_1, \dots, i_n\rangle.
\label{eq:square_state}
\end{equation}
Each qudit has dimension 4 in this representation, corresponding to the four possible positions in a $2\times2$ pixel block. The first qudit addresses the broad-scale block at the highest hierarchical level, while the subsequent ones ($i_2, i_3, ..., i_n$) address finer details within these blocks at lower levels. For instance, in a $2^2 \times 2^2$ image in \cref{fig:square_encoding}, the state $\ket{0,3}$ represents the top-left block and, within that block, the bottom-right corner pixel. The amplitude $c_{0,3}$ encodes the respective pixel value, effectively storing the grayscale value or information of the matrix in the quantum state amplitude.

The encoding is restricted to images of size $2^n \times 2^n$. Any other $l \times k$ array has to be padded to the next power of two \cite{cichocki2014tensornetworksbigdata}, cropped, or resized \cite{Jobst_Shen_Riofrio_Shishenina_Pollmann_2024a}.

\subsection{Matrix product states}

Matrix product states provide a compact way to represent high-dimensional data, originally developed in quantum many body physics for describing large systems and making simulations on classical computers tractable.

\begin{figure}[h!]
    \centering
    \begin{tikzpicture}[scale=0.8]
        \def\nodespacing{1.5}
        \def\linewidth{1.2}

        \foreach \i in {1,2,3} {
            \node[circle, draw, minimum size=0.6cm] (N\i) at (\i * \nodespacing, 0) {};

            \draw (\i * \nodespacing, -0.4) -- ++(0, -0.8) node[below] {\(i_{\i}\)};
        }

        \draw (0.3, 0) -- (N1) node[midway, above] {\(a_{0}\)};

        \foreach \i in {1,2} {
            \draw (N\i) -- (N\the\numexpr\i+1) node[midway, above] {\(a_{\i}\)};
        }

        \draw (N3) -- ++(\linewidth, 0) node[midway, above] {\(a_{3}\)};

        \node at (6, 0) {\(\dots\)};

        \node[circle, draw, minimum size=0.6cm] (N4) at (7.6, 0) {};
        \node[circle, draw, minimum size=0.6cm] (N5) at (9.1, 0) {};

        \draw (7.6, -0.4) -- ++(0, -0.8) node[below] {\(i_{n-1}\)};
        \draw (9.1, -0.4) -- ++(0, -0.8) node[below] {\(i_{n}\)};

        \draw (6.3, 0) -- (N4) node[midway, above] {\(a_{n-2}\)};

        \draw (N4) -- (N5) node[midway, above] {\(a_{n-1}\)};
        \draw (N5) -- ++(\linewidth, 0) node[midway, above] {\(a_{n}\)};

    \end{tikzpicture}
    \caption{Schematic of a Matrix Product State (MPS) with open boundary conditions. Each circle represents a tensor $M^{(\ell)}$ at site $\ell$. Vertical legs labeled $i_\ell$ denote the physical (qudit) indices, while horizontal legs labeled $a_\ell$ denote the virtual bond indices connecting adjacent tensors. The bond dimension $\chi_\ell = \dim(\text{$a_\ell$})$ controls the expressiveness of the representation.}
    \label{fig:mps}
\end{figure}
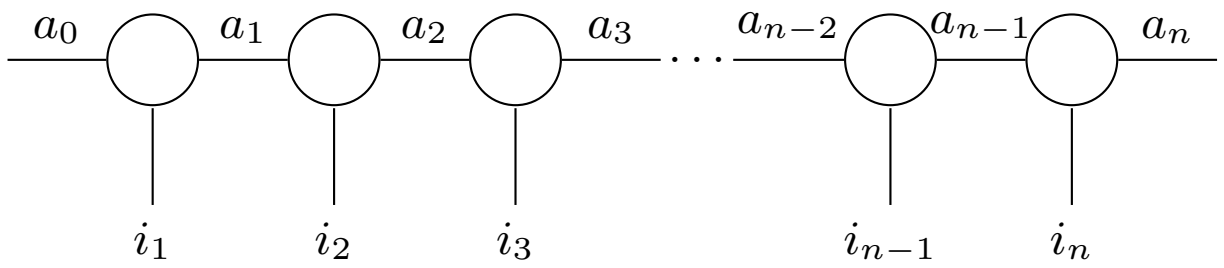

An image represented as such a quantum state as in \cref{eq:square_state} can be converted to an MPS state format using consecutive applications of the singular value decomposition (SVD)
\begin{equation}
\resizebox{\linewidth}{!}{$\displaystyle |\psi_{2^n \times 2^n}\rangle = \sum_{\{i\}} \sum_{\{a\}} M^{(1)}_{i_1,a_0 a_1}\, M^{(2)}_{i_2,a_1 a_2} \!\cdots\! M^{(n)}_{i_n,a_{n-1} a_n} |i_1,\!\dots\!, i_n\rangle,$}
\end{equation}
where we use open boundary conditions ($a_0 = a_n = 1$), matching Fig.~\ref{fig:mps}. The tensors $M^{(\ell)}_{i_\ell,a_{\ell-1}a_\ell}$ are real, with physical indices $i_\ell = 0, \dots, 3$ and virtual bond indices $a_\ell = 1, \dots, \chi_\ell$.

The MPS representation of an image can be interpreted as follows: The first tensor, $M^{(1)}$, encodes the highest hierarchical level ($i_1$), the second tensor the next ($i_2$), and so on. In quantum states the size of the virtual bonds $\chi_\ell$ between the tensors corresponds to the degree of entanglement between sites in a lattice model. In this context, the virtual bonds represent the correlations between hierarchical blocks, capturing how nearby pixels are correlated from the highest to the lowest level.

\section{Generalized Hierarchical Block Encoding Overview}
\label{sec:overview}

\begin{figure}[h!]
    \centering
    \includegraphics[width=0.48\textwidth]{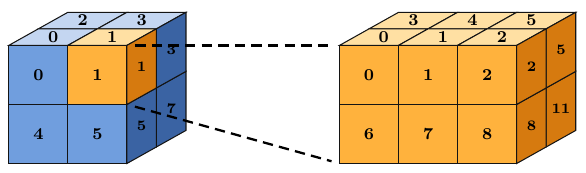}
    \caption{Hierarchical block structure for a $4\times4\times6$ tensor, with $\tilde n=2$ levels. Left: the $Q_1=2\cdot2\cdot2=8$ level-1 blocks, labeled by $q_1$; each level-1 block holds $2\times2\times3$ voxels. Right: the highlighted level-1 block $q_1=1$ enlarged, with its $Q_2=2\cdot2\cdot3=12$ level-2 blocks, here single voxels, labeled by $q_2$. Each voxel is labeled by the pair $(q_1,q_2)$.}
    \label{fig:3dblocks}
\end{figure}

G-HBE extends the real-ket  block encoding of \cite{Latorre2005} (restricted to $2^n\times2^n$ images, see Fig.~\ref{fig:square_encoding}) to arbitrary $N$-dimensional arrays of size $d_1\times d_2\times\cdots\times d_N$.  As an illustrative example, consider the tensor $A\in\mathbb R^{4\times4\times6}$ in Fig.~\ref{fig:3dblocks}.  The G-HBE map is constructed in five steps:

\begin{enumerate}
  \item \textbf{Prime factorization.}  Factor each dimension:
  \[
    4 = 2\cdot2,\quad
    4 = 2\cdot2,\quad
    6 = 2\cdot3.
  \]
  \item \textbf{Block construction.}  Group the prime factors into $\tilde n=\min(n_1,n_2,n_3)=2$ levels. Level~1 divides the tensor into level-1 blocks, and level~2 divides each level-1 block into level-2 blocks, which for $\tilde n=2$ are single voxels. The numbers of blocks along the three axes are
  \[
    \text{Level 1: }(2\times2\times2),\quad
    \text{Level 2: }(2\times2\times3).
  \]
  \item \textbf{Local coordinates.}  For each original index tuple $(i_1,i_2,i_3)$, extract two local coordinate triples
  \[
    \bigl(h_1^{(1)},h_2^{(1)},h_3^{(1)}\bigr),\quad
    \bigl(h_1^{(2)},h_2^{(2)},h_3^{(2)}\bigr),
  \]
  one per hierarchy level, by successive integer division and modulo operations.
  \item \textbf{Flattening.}  Convert each triple into a single qudit index
  \[
    q_\ell = h_1^{(\ell)}\,(L_{2,\ell}L_{3,\ell}) \;+\; h_2^{(\ell)}\,L_{3,\ell} \;+\; h_3^{(\ell)},
    \quad \ell=1,2,
  \]
  where each level-$(\ell-1)$ block is divided into $L_{1,\ell}\times L_{2,\ell}\times L_{3,\ell}$ level-$\ell$ blocks, the whole tensor being the level-0 block.  Thus each voxel is bijectively mapped to $(q_1,q_2)$.
  \item  \textbf{MPS encoding.} Applying this map to tensor $A$ yields a re-indexed tensor $B(q_1,q_2)$.  The associated quantum state is then
\[
  \ket{\psi} \;=\;\sum_{q_1=0}^{Q_1-1}\sum_{q_2=0}^{Q_2-1} B(q_1,q_2)\,\ket{q_1\,q_2}
\] and by performing successive singular value decompositions one obtains the Matrix Product State (MPS) representation. The MPS has two sites, with physical dimensions $Q_1=8$ and $Q_2=12$.
\end{enumerate}

By truncating small singular values on the virtual bonds, we achieve efficient, tunable compression of the original data.
For completeness, we note that in applied mathematics the reindexed tensor $B$ is related to a quantized (quantics) tensor train (QTT) \cite{oseledets2009approximation, khoromskij2011quantics}, the tensor-train (MPS) format applied to array indices written as digits. In that language, G-HBE yields a mixed-radix QTT in which the digits of all axes at a given level are fused into a single site, as in the two sites of dimension 8 and 12 above. What G-HBE contributes is the systematic construction of these sites for arbitrary shapes: the balanced assignment of prime factors to levels (Sec. IV B), which keeps the site dimensions comparable even when the axes have different numbers of prime factors.

The following section writes the same map for a general $N$-dimensional array. Two properties of the encoding matter for compression. The number of prime factors of each tensor dimension grows at most logarithmically with the dimension size, since any integer \(d\) has \(\mathcal{O}(\log d)\) prime factors. Once the data are stored as amplitudes of a multi-qudit state, each qudit label names the hierarchical block that contains a given pixel or voxel, and the state can be entangled across those cuts.

In the extreme case of a random image, the state is nearly maximally entangled: the Schmidt spectrum across any cut is essentially flat, which prevents effective truncation and thus hampers compression. By contrast, real-world data, especially natural 2D images or medical scans such as MRI and fMRI volumes, exhibit strong local correlations (neighboring pixels or voxels tend to have similar intensities). These correlations induce a rapidly decaying Schmidt spectrum, enabling efficient bond-dimension truncation in the MPS representation and hence high compression ratios. A more detailed discussion of this phenomenon can be found in Refs.~\cite{Latorre2005, Jobst_Shen_Riofrio_Shishenina_Pollmann_2024a}.

\section{Algorithm}
\label{sec:algorithm}
The $4\times4\times6$ example of the previous section is the same map written in coordinates below. In this section, we view a tensor as an \(N\)-dimensional array $A \in \mathbb{R}^{d_1 \times \dots \times d_N}$. Each axis has length $d_\alpha \in \mathbb{N}$ where $\alpha \in [1, \dots, N]$. We index the real-valued elements of this array as
\begin{equation}
A(i_1, i_2, \dots, i_N) \in \mathbb{R}.
\end{equation}
We then use the following steps to transform this array into a suitable MPS format.

\subsection{Prime factorization of each dimension}
We first expand the length $d_\alpha$ of each axis $\alpha$ into its prime factors with repeats, so that $d_\alpha=8$ gives the list $(2,2,2)$. We write
\begin{equation}
d_\alpha = \prod_{j=1}^{n_\alpha} \pi_{j,\alpha},
\end{equation}
where each $\pi_{j,\alpha}$ is prime and $n_\alpha$ is the length of that list.

In general, different axes are likely to have a different number of prime factors (i.e., \(n_\alpha \neq n_\beta\) for some \(\alpha \neq \beta\)). To give every axis the same number of hierarchical levels, we define
\begin{equation}
\tilde{n} = \min\{n_1, n_2, \dots, n_N\},
\end{equation}
which represents the minimum number of hierarchical levels.

Note that if any dimension $d_\alpha$ is itself a prime number, then $n_\alpha = 1$ and consequently $\tilde{n} = 1$, collapsing the entire encoding to a single hierarchical level. In this degenerate case, the MPS consists of a single tensor with physical dimension equal to the total number of elements, effectively eliminating the hierarchical structure and preventing meaningful compression. In practice, this can be avoided by padding the affected dimension by one element (e.g., $d_\alpha \to d_\alpha + 1$) before encoding, at the cost of a negligible increase in data size. Most real-world datasets (e.g., medical images with power-of-two or highly composite dimensions) do not have this issue.

The site count also matters when the same data is compressed in different ways. Cropping, slicing or stacking changes the axis lengths and with them the factor lists, so it can change $\tilde{n}$ for the whole array, and an array whose lengths have few prime factors is encoded with fewer sites. In the ablation of \cref{sec:m2} the MRI volumes are therefore compressed at their full size ($224 = 2^{5}\cdot 7$ giving $\tilde{n}=6$, against $\tilde{n}=8$ for their $256\times 256$ slices), and $\tilde{n}$ is recorded alongside every result.

\subsection{Construction of generalized hierarchical blocks}

If axis $\alpha$ has more prime factors than the axis with the fewest, $n_\alpha > \tilde{n}$, we multiply factors together until the axis has exactly $\tilde{n}$ composite sizes $\{L_{\alpha,1},\dots,L_{\alpha,\tilde{n}}\}$. We do this greedily, replacing the two smallest entries of the list by their product until $\tilde{n}$ entries remain, which keeps $\sum_\ell L_{\alpha,\ell}$ small. We then sort the $\tilde{n}$ composites and assign
\[
L_\alpha =
\begin{cases}
(L_{\alpha,1} \le \cdots \le L_{\alpha,\tilde{n}}) & \text{$\alpha$ odd}, \\
(L_{\alpha,1} \ge \cdots \ge L_{\alpha,\tilde{n}}) & \text{$\alpha$ even}.
\end{cases}
\]
For $4\times4\times6$ this gives $L_1=L_2=(2,2)$ and $L_3=(2,3)$, so $Q=(8,12)$ as in \cref{fig:3dblocks}.
Level $\ell$ then divides each level-$(\ell-1)$ block, the whole array for $\ell=1$, into $L_{1,\ell} \times \cdots \times L_{N,\ell}$ level-$\ell$ blocks. The physical dimension of the $\ell$-th qudit is $Q_\ell = \prod_{\alpha=1}^{N} L_{\alpha,\ell}$. Alternating the sort direction across axes stops all of the large factors from landing on the same level, so the $Q_\ell$ stay comparable and no single MPS site carries most of the array. Other groupings, for example by local correlation, are possible.

\subsection{Local coordinates construction}
To re-index the tensor, we express each original index \(i_\alpha\) (with \(0 \le i_\alpha < d_\alpha\)) in terms of \(\tilde{n}\) hierarchical digits \(\{h_\alpha^{(\ell)}\}_{\ell=1}^{\tilde{n}}\). For each axis \(\alpha\), the stride of level \(\ell\) is
\begin{equation}
s_\alpha^{(\ell)} = \prod_{j=\ell+1}^{\tilde{n}} L_{\alpha,j}.
\end{equation}
The local digits are then
\begin{align}
h_\alpha^{(1)} &= \left\lfloor \frac{i_\alpha}{s_\alpha^{(1)}} \right\rfloor, \\
h_\alpha^{(\ell)} &= \left\lfloor \frac{i_\alpha \bmod s_\alpha^{(\ell-1)}}{s_\alpha^{(\ell)}} \right\rfloor, \quad \text{for } 1 < \ell < \tilde{n}, \\
h_\alpha^{(\tilde{n})} &= i_\alpha \bmod s_\alpha^{(\tilde{n}-1)}.
\end{align}

Therefore, at each hierarchical level \(\ell\), the tuple
\[
\bigl(h_1^{(\ell)}, h_2^{(\ell)}, \dots, h_N^{(\ell)}\bigr)
\]
then indexes one of the $L_{1,\ell} \times \cdots \times L_{N,\ell}$ level-$\ell$ blocks inside its level-$(\ell-1)$ block, such as the $2\times2\times2$ level-1 blocks on the left of Fig.~\ref{fig:3dblocks}.

\subsection{Flattening to obtain the final qudit indices}
We then flatten these multi-indices into a single index \(q_\ell\) using row-major ordering:
\begin{equation}
q_\ell = \sum_{\alpha=1}^{N} h_\alpha^{(\ell)} \prod_{j=\alpha+1}^{N} L_{j,\ell}.
\end{equation}
The physical dimension of site $\ell$ is $Q_\ell = \prod_{\alpha=1}^{N} L_{\alpha,\ell}$, so $q_\ell \in \{0,1,\dots,Q_\ell-1\}$. The original array is the same numbers under the new labels,
\[
B(q_1, q_2, \dots, q_{\tilde{n}}) = A(i_1, i_2, \dots, i_N).
\]
For a $2^n\times2^n$ image both axes have $n$ prime factors of two, so $\tilde{n}=n$ and $Q_\ell=4$ at every site, and the map reduces to the real-ket encoding of \cref{eq:square_state}.

\subsection{Encoding the data as a matrix product state}
With the G-HBE reindexed tensor $B$ we can construct the quantum state
\[
\ket{\psi} = \sum_{q_1=0}^{Q_1 - 1} \sum_{q_2=0}^{Q_2 - 1} \cdots \sum_{q_{\tilde{n}}=0}^{Q_{\tilde{n}} - 1}
B(q_1, \ldots, q_{\tilde{n}})\, \ket{q_1\, q_2\, \ldots\, q_{\tilde{n}}}
\]

The constructed quantum state \(\ket{\psi}\) can be efficiently transformed into a \emph{Matrix Product State (MPS)} representation via a series of Singular Value Decomposition (SVD) operations \cite{Schollw_ck_2011}. This decomposition factorizes the high-dimensional data tensor \(B_{q_1,q_2,\dots,q_{\tilde{n}}}\) into a product of lower-dimensional tensors that capture the essential correlations within the data. Mathematically, the MPS representation is expressed as
\begin{equation}
\ket{\psi} = \sum_{\{q\},\{a\}} M^{(1)}_{q_1,a_0, a_1}
\cdots\, M^{(\tilde{n})}_{q_{\tilde{n}},a_{\tilde{n}-1}, a_{\tilde{n}}} \, \ket{q_1 q_2 \dots q_{\tilde{n}}},
\end{equation}
where:
\begin{itemize}
    \item \(M^{(\ell)}_{q_\ell,a_{\ell-1}, a_\ell}\) (with the boundary conditions \(a_0 = a_{\tilde{n}} = 1\)) are the tensors constituting the MPS for \(\ell = 1, 2, \dots, \tilde{n}\).
    \item The indices \(a_\ell\) run over the virtual bonds between adjacent tensors, which capture the entanglement and correlations.
\end{itemize}

The conversion from the dense tensor $B$ to MPS form proceeds by a sequence of reshapings and singular value decompositions (SVDs). Starting from the leftmost index $q_1$, one reshapes $B$ into a matrix of dimensions $Q_1 \times (Q_2 \cdots Q_{\tilde{n}})$ and applies an SVD:
\[
  B_{q_1,(q_2\cdots q_{\tilde{n}})} = \sum_{a_1=1}^{\chi_1} U_{q_1,a_1}\, \sigma_{a_1}\, V_{a_1,(q_2\cdots q_{\tilde{n}})}.
\]
The first MPS tensor is $M^{(1)}_{q_1,a_0,a_1} = U_{q_1,a_1}$ with $a_0=1$, and the remaining factor $\sigma_{a_1}\, V_{a_1,(q_2\cdots q_{\tilde{n}})}$ is reshaped into a matrix of dimensions $(\chi_1 \cdot Q_2) \times (Q_3 \cdots Q_{\tilde{n}})$ for the next SVD step. This procedure is repeated for each site $\ell = 2, \dots, \tilde{n}-1$, yielding the full set of MPS tensors $\{M^{(\ell)}\}$. The bond dimension $\chi_\ell$ at each bond equals the number of non-zero singular values and can grow up to $\min(Q_1 \cdots Q_\ell,\; Q_{\ell+1} \cdots Q_{\tilde{n}})$. Without any truncation, this decomposition is exact.

\subsection{Truncating small singular values}
\label{sec:truncation}

Compression is achieved by discarding small singular values during or after the SVD decomposition. For each virtual bond connecting site $\ell$ to site $\ell+1$, the SVD yields a set of singular values $\{\sigma_j^{(\ell)}\}_{j=1}^{\chi_\ell}$, ordered such that $\sigma_1^{(\ell)} \geq \sigma_2^{(\ell)} \geq \cdots \geq \sigma_{\chi_\ell}^{(\ell)}$. We introduce a relative discarded weight parameter $r \in [0, 1]$.  We use the MPS structures of the MQT YAQS library \cite{mqt_yaqs}. We determine the truncated bond dimension $\chi_\ell' \leq \chi_\ell$ by retaining the smallest number of singular values such that the sum of the squares of the discarded singular values is bounded by $r$ times the total sum of the squares. That is, $\chi_\ell'$ is chosen to satisfy

\begin{equation}
\label{eq:rsum2}
\sum_{j=\chi_\ell'+1}^{\chi_\ell} \big(\sigma_j^{(\ell)}\big)^2 \leq r \sum_{j=1}^{\chi_\ell} \big(\sigma_j^{(\ell)}\big)^2
\end{equation}

where the truncated bond dimension $\chi_\ell'$ is the number of retained singular values. After truncation, the MPS tensors on either side of the bond are updated accordingly, yielding a compressed representation. The cutoff $r$ provides a single tunable parameter that controls the trade-off between compression ratio and reconstruction error. At $r=0$ the MPS is exact, and larger $r$ discards more singular-value weight.

In our implementation, the MPS is first brought into right-canonical form by an LQ sweep from right to left, which factorizes each tensor as $M=TQ$ with $Q$ having orthonormal rows and absorbs the triangular factor $T$ into the left neighbour \cite{Schollw_ck_2011}, and this truncation is then applied sequentially from left to right across all bonds of the MPS. At each bond, the two adjacent tensors are contracted, an SVD is performed, and the singular values are truncated according to the relative squared-sum threshold before reconstructing the updated local tensors. The canonical form is what makes \cref{eq:rsum2} meaningful: with all tensors to the left of a bond left-orthonormal and all those to its right right-orthonormal, the singular values at that bond are the Schmidt coefficients of the corresponding bipartition, so the discarded weight is a fraction of the state norm rather than a gauge-dependent quantity.

Sequential truncation fixes each bond once and never returns to it, so the result need not be the best rank-constrained approximation of the exact state. We therefore also implemented a variational alternative, in which every tensor of the compressed state is a free parameter of a single objective, and measured it against sequential truncation on all three datasets. It does not improve the rate-distortion trade-off: mean SSIM over the swept compression ratios differs by $0.01$ to $0.03$ with no consistent winner, and the fidelity is lower for the variational run throughout. Held at the same bond cap, its sweeps change mean SSIM by less than $0.005$ and by at most ${\approx}0.01$ anywhere on the compression-ratio axis, so what separates the two schemes is how they allocate bond dimension rather than the optimization itself. The scheme, the measurement and an initialization study are in Appendix~\ref{app:variational}. The pipeline described here uses sequential truncation throughout.

\subsection{Quantizing the data type}
\label{sec:quantization}

After bond truncation, the MPS tensors $\{M^{(\ell)}\}$ contain 64-bit floating-point entries. To reduce storage requirements further, we apply a uniform scalar quantization to each tensor independently using an adjustable bit depth $k$. For each tensor $M^{(\ell)}$, we record its minimum value $m_\ell = \min M^{(\ell)}$ and maximum value $\mathcal{M}_\ell = \max M^{(\ell)}$, then linearly map the entries to unsigned $k$-bit integers via
\begin{equation}
\tilde{M}^{(\ell)}_{j} = \text{round}\left( \frac{M^{(\ell)}_{j} - m_\ell}{\mathcal{M}_\ell - m_\ell} \cdot (2^k - 1) \right).
\end{equation}

Because array structures and hardware natively align to 8-bit or 16-bit boundaries, storing an array of custom $k$-bit integers natively wastes space (e.g., zero-padding 12-bit numbers to 16-bit). To resolve this and maximize compression, we employ a vectorized continuous bit-packing scheme. By computing the exact starting bit offset for every $k$-bit integer, we insert the codes consecutively into a 16-bit unsigned integer stream without padding between adjacent elements. If a $k$-bit code does not fully fit into the remaining space of the current 16-bit word, the remainder spills over into the lower bits of the next 16-bit word. For $k=12$, four codes occupy exactly three 16-bit words; the codes are bit-shifted across word boundaries. This overlap allows the bitstream to maintain a dense footprint, ensuring a strict $64/k\times$ reduction in raw storage per element.

During decompression, the bitstream is unpacked and the inverse mapping reconstructs the approximate floating-point values:
\begin{equation}
\hat{M}^{(\ell)}_{j} = \frac{\tilde{M}^{(\ell)}_{j}}{2^k - 1} \cdot (\mathcal{M}_\ell - m_\ell) + m_\ell.
\end{equation}

The quantization introduces an additional source of error beyond SVD truncation; however, for $k$-bit precision, the absolute error per element is strictly bounded by $\frac{\mathcal{M}_\ell - m_\ell}{2(2^k - 1)}$ when $\mathcal{M}_\ell\neq m_\ell$, and a constant tensor is stored as $m_\ell$. This quantization error is small at $k=16$. On the MRI slices of \cref{fig:bit_comparison} the resulting cap is $0.999$ for $k=12$ and $0.96$ for $k=8$. The rounding error is spread almost uniformly over the tensor entries, and therefore over all singular directions, whereas the data is concentrated in the leading ones. Truncating the small singular values thus removes most of the rounding error and little of the signal, since the discarded directions are then never stored and never rounded. At low bit depths a mild truncation therefore improves the reconstruction before it degrades it, which is visible at $k=8$ in \cref{fig:bit_comparison} and shown directly in Appendix~\ref{app:quant}.

\subsection{Applying gzip}

As a final compression stage, the packed bitstream of each quantized MPS tensor $\tilde{M}^{(\ell)}$ is written to bytes and compressed with \texttt{gzip} (DEFLATE). After SVD truncation the tensors often contain repeated runs, which gzip reduces further.

Each tensor's packed array is compressed independently. To ensure full reconstruction, the compressed byte streams are logically stored alongside the metadata required for decompression: the original tensor network topology and data shape, the tensor shapes, the quantization bit depth $k$, and the per-tensor boundary values $(m_\ell, \mathcal{M}_\ell)$.

The total compressed payload size is therefore defined as the sum of the independently compressed tensors:
\begin{equation}
S_{\text{compressed}} = S_{\text{meta}} + \sum_{\ell=1}^{\tilde{n}} |\texttt{gzip}(\tilde{M}^{(\ell)})|,
\end{equation}
where $|\texttt{gzip}(\cdot)|$ denotes the byte size after gzip compression, and we write $C^{(\ell)}$ for the gzip stream of tensor $\ell$. Shapes, $k$ and the pairs $(m_\ell,\mathcal{M}_\ell)$ are stored for decoding, and $S_{\text{meta}}$ is their byte count. This metadata amounts to 231 bytes for an MRI volume (six tensors), 127 bytes for an fMRI series (three), and 299 bytes for a 2D slice (eight). It is negligible for the 3D and 4D data at every reported compression ratio. For the slices at high compression ratios the payload shrinks to a few hundred bytes, and counting the metadata caps the achievable slice compression ratio near $250$. The on-disk compression ratio reported in our benchmarks is evaluated as $S_{\text{original}} / S_{\text{compressed}}$, where $S_{\text{original}}$ is the uncompressed file size of the original data stored at its native bit depth.

\subsection{Compression pipeline summary}

To summarize, the full compression pipeline consists of four lossy/lossless stages applied in sequence:
\begin{enumerate}
  \item \textbf{G-HBE reindexing} (lossless): the input tensor is bijectively remapped into a multi-qudit tensor $B(q_1, \dots, q_{\tilde{n}})$ via the hierarchical block encoding.
  \item \textbf{SVD truncation} (lossy): the tensor is decomposed into MPS form and each bond is truncated at the discarded-weight cutoff $r$ of \cref{eq:rsum2}.
  \item \textbf{Quantization} (lossy): each MPS tensor is linearly mapped from 64-bit floating-point to an adjustable $k$-bit unsigned integer and packed into a dense bitstream.
  \item \textbf{Gzip} (lossless): each quantized tensor bitstream is entropy-coded using DEFLATE.
\end{enumerate}
The dominant source of reconstruction error is the SVD truncation; quantization adds a smaller perturbation. Decomposed across the stages, the measured on-disk sizes confirm this. Relative to the original's native 16-bit depth, the truncation contributes almost the entire compression factor, the $k=16$ quantization stores each retained element at the original width (a factor of $1.00$), and gzip contributes a factor between $0.78$ and $0.90$ at the highest compression ratios, where it expands the packed streams. The cutoff $r$ is the parameter we sweep in the experiments.

Algorithm~\ref{alg:mps_compression} is the compression pipeline.

\begin{algorithm}[H]
\caption{MPS-Based Data Compression with Generalized Hierarchical Block Encoding}
\label{alg:mps_compression}
\begin{algorithmic}[1]
\State \textbf{Input:} Dataset \(D\), singular value cutoff \(r\), quantization bit depth \(k\)
\State \textbf{Preprocessing:}
\State Generate hierarchical block index mapping based on \(D\)'s shape
\State Re-index the data into a hierarchical block structured tensor \(B\) using the mapping
\State \textbf{Encoding and Compression:}
\State Perform consecutive SVDs on \(B\) to obtain its MPS representation
\State Truncate each bond so that the discarded fraction of \(\sum_j \sigma_j^2\) is at most \(r\) (\cref{eq:rsum2})
\State Quantize the MPS tensor elements to \(k\)-bit integers and pack them into a continuous bitstream
\State Compress each packed MPS tensor bitstream independently using gzip
\State \textbf{Return:} List of gzip byte streams \(\{C^{(\ell)}\}\) alongside decompression metadata (original data shape, tensor shapes, \(k\), and boundary limits)
\end{algorithmic}
\end{algorithm}

We developed two algorithms: one for the compression and one for the decompression of arbitrary-sized arrays using Matrix Product States (MPS) coupled with our Generalized Hierarchical Block Encoding (G-HBE). In the compression pipeline (Algorithm~\mbox{\ref{alg:mps_compression}}), one begins with an arbitrary-sized array. The algorithm then generates a G-HBE map based on the original array's shape and uses it to bijectively re-index the data into a hierarchical block-structured tensor. Subsequently, the re-indexed tensor is encoded into an MPS through a sequence of Singular Value Decompositions (SVDs). Lossy compression is achieved by truncating each bond at the discarded-weight cutoff \(r\), so that the discarded fraction of \(\sum_j \sigma_j^2\) is at most \(r\) (\cref{eq:rsum2}). To further minimize the disk footprint, every floating-point element within the resulting MPS tensors \(\{M^{(\ell)}\}\) is uniformly scalar-quantized to an adjustable \(k\)-bit depth, mapping values to the integer range \([0, 2^k - 1]\). These integers are packed consecutively into a dense bitstream. Finally, each tensor's bitstream is independently compressed using the lossless gzip algorithm, yielding the final compressed data representation.

\begin{algorithm}[H]
\caption{MPS-Based Data Decompression with Generalized Hierarchical Block Encoding}
\label{alg:decompression}
\begin{algorithmic}[1]
\State \textbf{Input:} List of compressed MPS byte streams \(\{C^{(\ell)}\}\) and decompression metadata
\State \textbf{Decompression:}
\State Decompress each byte stream using gzip to recover the packed integer bitstreams
\State Unpack the bitstreams and dequantize the \(k\)-bit integers back to the original floating-point range using the boundary metadata
\State Contract the MPS tensor network to reconstruct the hierarchical block tensor \(B\)
\State \textbf{Inverse Processing:}
\State Regenerate the hierarchical block index mapping from the original data array shape
\State Re-index the tensor \(B\) back to its native macroscopic format using the mapping
\State \textbf{Return:} Decompressed data array \(D\)
\end{algorithmic}
\end{algorithm}

The decompression procedure (Algorithm~\ref{alg:decompression}) strictly reverses these steps. First, the gzip-compressed MPS streams are decompressed, unpacked, and dequantized back into approximate floating-point tensors using the stored boundary limits and bit depth \(k\). The MPS structure is then contracted to reconstruct the G-HBE indexed tensor. Leveraging the stored original data shape, the hierarchical block encoding map is regenerated to re-index the tensor back to its native macroscopic format. 

\section{Experimental results and discussion}
\label{sec:results}

\subsection{Datasets and metrics}

We evaluated our G-HBE compression algorithm on a variety of datasets spanning two to four dimensions.  For 4D data, we used the OpenfMRI ds000011 dataset \cite{openfMRI}, which comprises 84 fMRI time series volumes.  For 3D data, we benchmarked on the OpenNeuro ds003799 structural MRI dataset \cite{FINK202170}, containing 144 scans from a longitudinal exercise intervention study. To obtain 2D benchmarks, we took from every 3D MRI datapoint the three
central cross-sections, one perpendicular to each axis, giving 432 slices.

\label{sec:metrics}Compression quality was assessed with three metrics.  The Structural Similarity Index (SSIM) \cite{SSIM_Paper} estimates perceptual quality between the original and reconstructed images,
\begin{equation}
  \label{eq:ssim}
  \mathrm{SSIM}(x,y) = \frac{\bigl(2\mu_x\mu_y + C_1\bigr)\bigl(2\sigma_{xy} + C_2\bigr)}{\bigl(\mu_x^2 + \mu_y^2 + C_1\bigr)\bigl(\sigma_x^2 + \sigma_y^2 + C_2\bigr)},
\end{equation}
where $\mu_x$, $\sigma_x^2$ and $\sigma_{xy}$ are the local means, variances and covariance of the two images taken over a sliding $7\times7$ window, and $C_1 = (K_1 L)^2$ and $C_2 = (K_2 L)^2$ with $K_1 = 0.01$, $K_2 = 0.03$ stabilize the ratio where the denominators approach zero. Here $L$ is the dynamic range of the image being scored, that is the difference
\begin{equation}
  \label{eq:datarange}
  L = \max_{\mathbf{i}} x(\mathbf{i}) - \min_{\mathbf{i}} x(\mathbf{i})
\end{equation}
between its largest and smallest pixel value. The reported SSIM is the mean over all window positions.  

The Peak Signal-to-Noise Ratio (PSNR) \cite{psnr} is defined by
\begin{align}
  \mathrm{PSNR} &= 10 \log_{10}\!\Bigl(\frac{\mathrm{MAX}_f^2}{\mathrm{MSE}}\Bigr), \\
  \mathrm{MSE} &= \frac{1}{\prod_{\alpha=1}^N d_\alpha}\sum_{\mathbf{i}}\bigl(f(\mathbf{i}) - g(\mathbf{i})\bigr)^2. \label{eq:mse}
\end{align}
where $f$ and $g$ are the original and decompressed tensors and $\mathrm{MAX}_f$ is the maximum pixel intensity.  

Finally, we computed the fidelity
\begin{equation}
  \label{eq:fidelity}
  F = \bigl|\langle \tilde\psi \mid \psi \rangle\bigr|^2,
\end{equation}
measuring the overlap between the uncompressed MPS $|\psi\rangle$ and compressed MPS $|\tilde\psi\rangle$. Both states are normalized to unit norm before the overlap is taken, so $F$ ranges from $0$ to $1$ and reaches $1$ only when the compressed state is proportional to the exact one.

We evaluate these metrics on our data as follows. Each 2D point is one independently compressed slice (432 files), and each 3D or 4D point is one array compressed as a whole. SSIM on a 3D array is the mean of the per-slice SSIM over all slices along all three axes. On a 4D array it is the mean over time of that value. Each slice is scored with its own $L$. Writing $x$ for one slice of the original and $y$ for the same slice of the reconstruction, as in \cref{eq:ssim}, we set $L = \max\{\max x,\ \max y\} - \min\{\min x,\ \min y\}$, which is the smallest range containing both images. Negative values in $y$ are set to zero before $L$ is formed. PSNR is computed once per array from the volumetric MSE of \cref{eq:mse}. SSIM and PSNR compare the original array to the array after the full pipeline. Fidelity compares the truncated and quantized MPS to the exact MPS. Gzip is lossless and does not enter. The value computed before quantization differs by less than $2\times10^{-6}$ at $k=16$. Each sweep applies its cutoffs in increasing order to the same MPS, so a point labelled $r$ has also been truncated at every smaller cutoff of that sweep and $r$ names an operating point rather than a single-shot setting. Quantization is applied to a copy at each point and never feeds back into the truncation.

\begin{figure*}[t]
    \centering
    \includegraphics[width=0.95\textwidth]{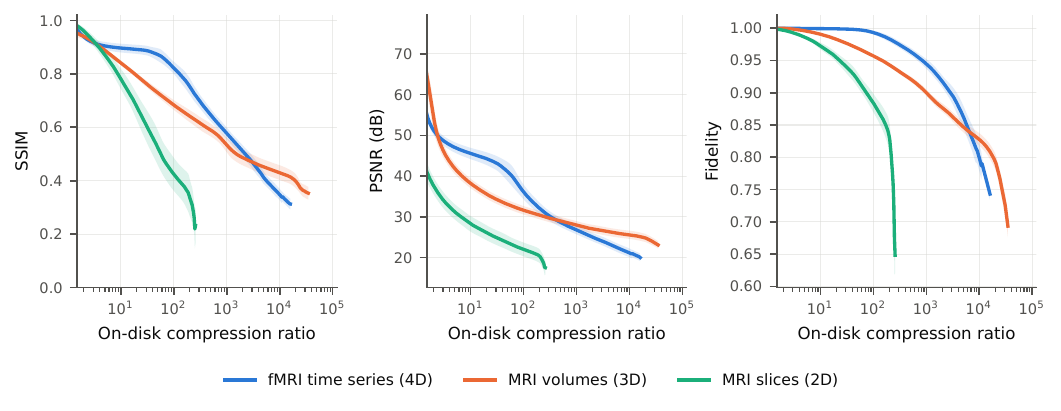}\\[-2pt]
    \caption{SSIM, PSNR and fidelity against on-disk compression ratio (log scale) for the three datasets. Lines are means and bands are one standard deviation.}
    \label{fig:rate_curves}
\end{figure*}

\begin{figure}[h!]
    \centering
    \setlength{\tabcolsep}{2pt}
    \begin{tabular}{@{}ccc@{}}
        \multicolumn{3}{@{}l@{}}{\footnotesize\itshape the whole 3D volume is compressed, then this slice is taken out of it}\\[1pt]
        \includegraphics[width=0.31\columnwidth]{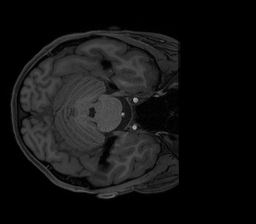} &
        \includegraphics[width=0.31\columnwidth]{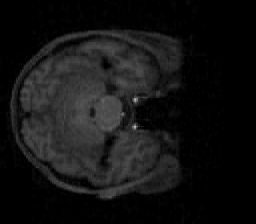} &
        \includegraphics[width=0.31\columnwidth]{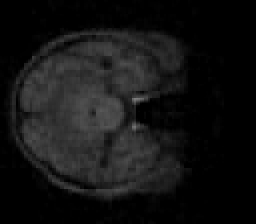} \\
        {\footnotesize original} &
        {\footnotesize \shortstack{$48\times$ smaller\\ SSIM $0.80$\\ PSNR $29.5$}} &
        {\footnotesize \shortstack{$188\times$ smaller\\ SSIM $0.66$\\ PSNR $26.2$}} \\[6pt]
        \multicolumn{3}{@{}l@{}}{\footnotesize\itshape this slice alone is compressed}\\[1pt]
        \includegraphics[width=0.31\columnwidth]{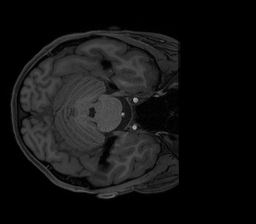} &
        \includegraphics[width=0.31\columnwidth]{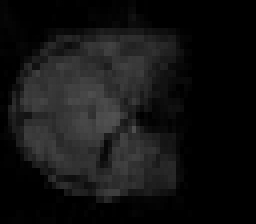} &
        \includegraphics[width=0.31\columnwidth]{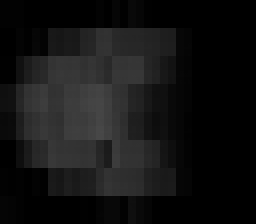} \\
        {\footnotesize original} &
        {\footnotesize \shortstack{$49\times$ smaller\\ SSIM $0.60$\\ PSNR $24.9$}} &
        {\footnotesize \shortstack{$171\times$ smaller\\ SSIM $0.51$\\ PSNR $22.8$}}
    \end{tabular}
    \caption{The same MRI slice, index $128$, compressed in two ways. In the top row the whole volume is compressed and the slice is then taken out of it. In the bottom row the slice is compressed by itself. Both rows are scored on the slice shown, and each column holds the compression ratio roughly fixed, so the two rows can be read against each other. Compressing the volume keeps anatomy that the slice-only encoding has already lost. All panels use $k=16$, the truncation cutoffs are $r=2.0\times10^{-3}$ and $4.0\times10^{-3}$ in the top row and $3.0\times10^{-2}$ and $9.3\times10^{-2}$ in the bottom row.}
    \label{fig:volume_slice_comparison}
\end{figure}

Figure~\mbox{\ref{fig:volume_slice_comparison}} compares the two encodings on a single volume. At compression ratio ${\approx}48$ the slice extracted from the compressed volume keeps SSIM $0.80$ and PSNR $29.5$, against $0.60$ and $24.9$ for the same slice compressed on its own. At the higher compression ratio the independently compressed slice retains almost no anatomy, even though it is the less compressed of the two, $171\times$ against $188\times$.

\Cref{fig:rate_curves} shows SSIM, PSNR and fidelity against on-disk compression ratio, averaged over each dataset (fMRI series, MRI volumes, and MRI slices). One series has a time axis of prime length ($T=113$). It is padded by one timepoint with edge replication, as prescribed in \cref{sec:algorithm}, scored against the unpadded original, and included. Its curve is consistent with the remaining series. At compression ratio $100$ the means are SSIM $0.82$ (fMRI), $0.68$ (MRI volumes) and $0.43$ (MRI slices). Above compression ratio $3.4$ the ordering follows dimension, and below compression ratio $3.3$ the slices have the highest SSIM. The three curves can be compared up to compression ratio ${\approx}250$, where the slice sweep ends. Above that the 4D and 3D curves approach each other and cross near compression ratio $3\times10^{3}$, and beyond the crossing the MRI volumes have the higher SSIM.

It is important to note the distinction between these metrics. While fidelity effectively benchmarks the mathematical preservation of the quantum state, it serves as an inadequate proxy for perceptual image quality. In \cref{fig:rate_curves}, at compression ratio $100$ the MRI volumes still have fidelity $0.96$ while SSIM is already $0.68$, and the slices have fidelity $0.88$ at SSIM $0.43$. Most of the state norm can be kept after the anatomy that SSIM scores has already gone.

\begin{figure*}[t]
    \centering
    \includegraphics[width=0.95\textwidth]{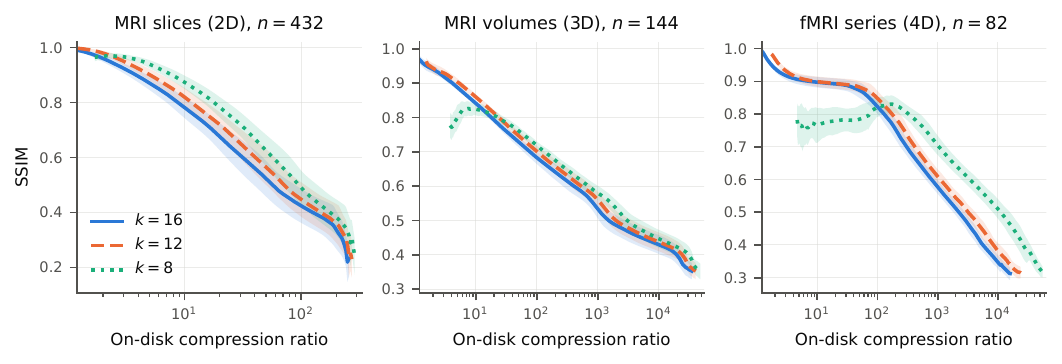}
    \caption{SSIM against on-disk compression ratio for $k\in\{16,12,8\}$ on the MRI slices (2D), the MRI volumes (3D) and the fMRI series (4D). Within each panel the three curves average the same arrays. Lower bit depths raise SSIM at a given compression ratio. The depth with the highest mean SSIM changes from $k=12$ to $k=8$ at compression ratio $2.3$ on the slices, $26$ on the volumes and $132$ on the fMRI series. The initial rise of the $k=8$ curves on the volumes and the fMRI series is the 8-bit rounding error shrinking as truncation leaves fewer tensor entries to round (Appendix~\ref{app:quant}). Lines are means and bands are one standard deviation.}
    \label{fig:bit_comparison}
\end{figure*}

Optimizing the bit depth during the final quantization stage yields measurable performance gains. Reducing the quantization from 16 bits to 12 bits improves the overall quality-compression ratio. As shown in Figure~\ref{fig:bit_comparison}, the 12-bit encoded images maintain a higher SSIM for equivalent compression factors ($+0.02$ to $+0.04$ SSIM at compression ratios between $10$ and $100$ on the MRI slices, with $k=8$ gaining a further $\approx 0.05$). However, lower bit depths bound the attainable quality before any truncation. On the MRI slices the cap is $0.999$ for $k=12$ and $0.96$ for $k=8$. On the volumes and the fMRI series the $k=8$ curves first rise with the compression ratio. This is the denoising effect of truncation described in \cref{sec:quantization}. The 8-bit rounding error is removed before the anatomy is, and once the truncation error dominates the three depths behave alike. Appendix~\ref{app:quant} shows the effect at equal truncation.

\subsection{Same-array dimension ablation}
\label{sec:m2}

The three curves of \cref{fig:rate_curves} come from different data, so dimension is not the only thing that changes between them. They also differ in what was imaged, at what resolution, and with how much noise. To isolate dimension we compress the same array at each dimensionality and change only the cut. Each fMRI block of 16 consecutive timepoints is encoded once as a whole 4D tensor, once as its per-timepoint 3D volumes and once as independent 2D slices. Each full MRI volume is encoded once in 3D and once as all of its 224 axial slices. At every cutoff the pieces are decompressed and reassembled, the quality metric is computed once on the reassembled block, and the stored size is the sum over the pieces. The metric is therefore the same quantity however the block was split.

\begin{figure*}[t]
    \centering
    \includegraphics[width=0.95\textwidth]{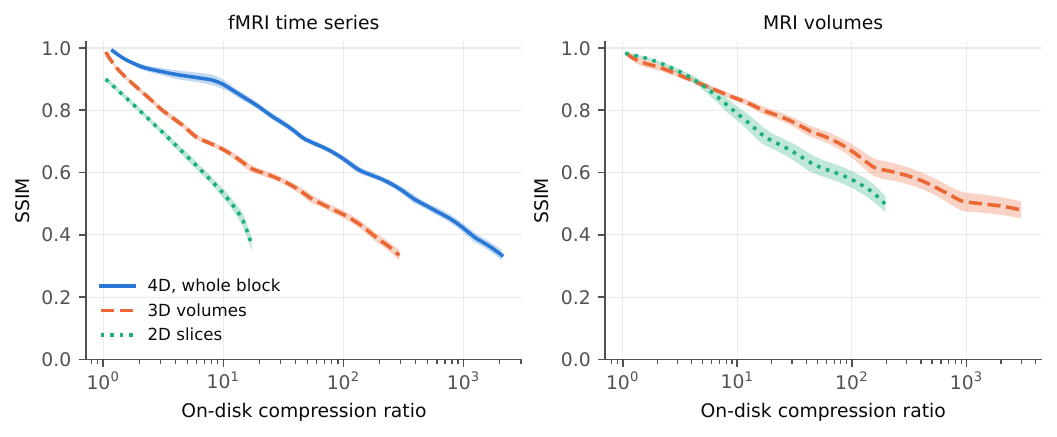}
    \caption{Dimensionality isolated on identical data. Left: each fMRI block of $16$ consecutive timepoints forms one 4D tensor that we later compress with G-HBE. The same block is then split into its $16$ per-timepoint 3D volumes, and each of those into its $30$ 2D planes, giving $480$ planes in all. Each piece is compressed separately. Right: in the same manner but on the strictly 3D MRI data each volume forms one 3D tensor which is later compressed, and each 3D tensor is split into its $224$ axial slices, each compressed individually. At each cutoff the pieces are decompressed and reassembled, SSIM is evaluated once on the reassembled block, and the stored size is the sum over the pieces including their decoding metadata. Curves are means over blocks, each block contributing to every curve in its panel. Each block is interpolated onto a shared compression-ratio grid before averaging, so the mean and the band refer to a common on-disk compression ratio.}
    \label{fig:m2_ablation}
\end{figure*}

\Cref{fig:m2_ablation} shows the result. For the fMRI blocks, at a matched mean SSIM of $0.80$ the whole 4D encoding stores the data at on-disk compression ratio $21.6$, against $3.1$ for the same voxels cut into 3D volumes and $2.0$ cut into 2D slices. At SSIM $0.90$ the 4D encoding reaches compression ratio $7.5$ against $1.6$ for the 3D cut, the 2D curve having already fallen below $0.90$ at the lowest compression ratio covered. For the MRI volumes the 3D encoding reaches compression ratio $16.7$ at SSIM $0.80$ against $9.2$ for its own slices, while at SSIM $0.90$ the two are nearly equal ($3.8$ against $4.1$), consistent with the low-compression-ratio crossover seen in \cref{fig:rate_curves}. Compared at matched compression ratio and block by block, the 4D encoding gives the higher SSIM than the per-timepoint 3D cut in all fMRI blocks at every compression ratio where both are defined, and the same holds for 4D against 2D and for 3D against 2D. For the MRI volumes the two cuts are indistinguishable below compression ratio ${\approx}5$, staying within $0.01$ SSIM of each other and crossing at $4.8$, and the 3D encoding leads beyond it by $0.07$ to $0.10$ SSIM. The two panels differ because cutting an fMRI block along time gives $16$ volumes that are near-copies of one another, and every one of them is then stored in full, so most of the file is spent on the same volume written over and over. The whole-block encoding stores it once. That is why the 4D cut leads even at the lowest compression ratios. The slices of an anatomical volume are genuinely different pictures, so cutting a volume into them produces little duplication and costs correspondingly little. On the same data, the higher-dimensional encoding therefore retains more quality per stored byte once the compression ratio is moderate. The gap is widest in the middle of the range, reaching $0.21$ SSIM near compression ratio $20$ for the fMRI blocks and $0.10$ for the MRI volumes, and it persists to the end of the sweep.

\subsection{Comparison with classical codecs}
\label{sec:m1}

\begin{figure*}[t]
    \centering
    \includegraphics[width=0.95\textwidth]{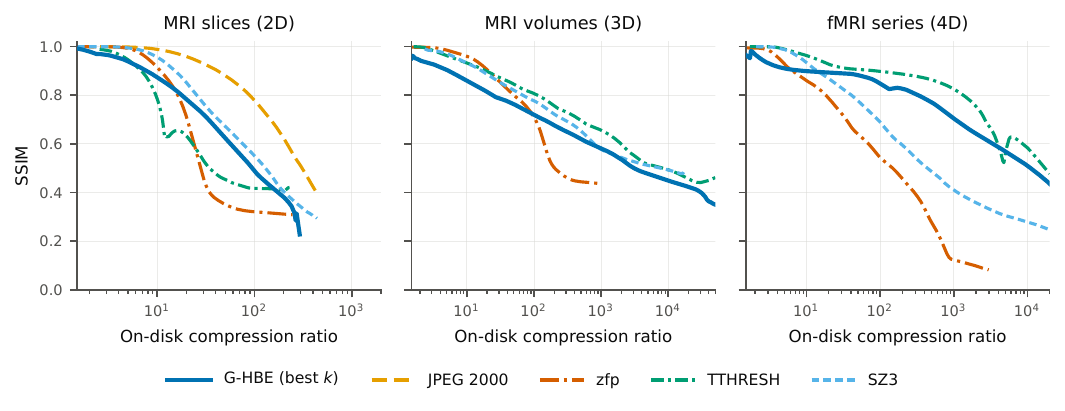}
    \caption{G-HBE against classical codecs on the same data. Left: independently encoded 2D MRI slices, $n=144$, against JPEG 2000, zfp, TTHRESH and SZ3. Center: 3D MRI volumes, $n=48$. Right: 4D fMRI series, $n=82$, both against zfp, TTHRESH and SZ3. JPEG 2000 is an image codec and is run on the 2D slices only; the other three compress each array in its native dimension. G-HBE is shown at its best bit depth, that is at each compression ratio the largest of the three mean SSIM values for $k\in\{16,12,8\}$ of \cref{fig:bit_comparison}, the depth one would choose for that target compression ratio. Every codec curve is likewise an envelope over the codec's own quality setting. Lines are means over the samples of each panel.}
    \label{fig:m1_codecs}
\end{figure*}

The classical codecs cited in the introduction are the natural baseline, so we compare against them on identical data. JPEG 2000 \cite{skodras2001jpeg2000} is an image codec, so we run it on the 2D slices only. The other three baselines take an array of any shape and compress it in its native dimension, so we run them on all three datasets, and each represents a different family. zfp \cite{lindstrom2014zfp} is a transform codec for floating-point arrays, coding the array in blocks of $4^N$ values. SZ3 \cite{liang2023sz3} is a prediction-based error-bounded compressor. It predicts each value from its already decoded neighbours, by multilevel interpolation or a Lorenzo stencil, and quantises the residual against a pointwise error bound. TTHRESH \cite{ballester2020tthresh} is the closest in kind to our own method, taking the higher-order singular value decomposition of the whole array and bit-plane coding the resulting core, so that it too replaces the data by a low-rank tensor factorisation rather than by a transform or a predictor. All three are bounded in the number of axes they can take. zfp and SZ3 refuse an array of more than four dimensions outright, and TTHRESH, while it has no such fixed limit, stores a core whose size is the product of the ranks it keeps along every axis, so its cost grows exponentially in the number of axes. The comparison is therefore made in the only regime these baselines admit, that of a few large axes. The MPS representation is the one whose size stays linear in the number of axes, which is what allows the prime-factor reshaping to introduce many small ones. G-HBE is taken at its best bit depth at each compression ratio (\cref{fig:bit_comparison}).

\Cref{fig:m1_codecs} shows the comparison. On the 2D slices JPEG 2000 is better at every compression ratio, with mean SSIM $0.88$ at compression ratio $50$ against $0.62$ for G-HBE, and SZ3 is better throughout as well, $0.67$ against $0.62$ at the same point. On the 3D volumes TTHRESH leads across the whole range, $0.81$ against $0.72$ at compression ratio $100$ and $0.66$ against $0.58$ at compression ratio $1000$. On the 4D series that gap narrows to $0.90$ against $0.85$ at compression ratio $100$, and TTHRESH stays ahead until compression ratio $4200$. G-HBE passes zfp at compression ratio $15$ on the slices, $95$ on the volumes and $6$ on the series, and passes SZ3 at compression ratio $15$ on the series, where at compression ratio $1000$ SZ3 retains $0.41$ against $0.70$. The tensor decomposition is therefore the strongest of these baselines on the volumetric data, which is what the two methods that factorise rather than transform or predict have in common. What G-HBE adds is not a better codec but a single representation that grows with the dimension of the data, and the result of \cref{sec:m2} that encoding jointly across more dimensions retains more quality per byte holds on identical data independently of this comparison. Fidelity is not defined for the codecs and is not compared.

\section{Conclusion and Outlook}

We have introduced the \emph{Generalized Hierarchical Block Encoding} (G-HBE), a fully quantum-inspired compression framework built on Matrix Product State (MPS) decomposition and bond-dimension truncation. By prime-factorizing each tensor dimension and assembling a balanced hierarchy of composite blocks, G-HBE eliminates the restrictive $2^n\times2^n$ requirement of earlier encodings, mapping an array of any shape and any number of axes onto a representation whose size grows only linearly with that number. Successive singular-value decompositions then yield an MPS representation whose virtual bonds can be truncated to achieve a flexible trade-off between compression ratio and reconstruction fidelity.

Our benchmarks on 2D MRI slices, full 3D MRI volumes and 4D fMRI time series show that an array is best compressed in one piece. The controlled form of this result holds on identical data, where only the cut changes: a block of fMRI timepoints encoded as a single tensor reaches compression ratio $21.6$ at mean SSIM $0.80$, against $3.1$ when the same block is stored volume by volume and $2.0$ when it is stored slice by slice, and an MRI volume reaches $16.7$ against $9.2$ for its own slices. Cutting an array into lower-dimensional pieces stores what they share once per piece, and the cost of that repetition grows with the number of axes given up. Among the classical compression algorithms JPEG 2000 is better in 2D, while TTHRESH leads in 3D and 4D by a margin that narrows as the dimension grows, from $0.09$ SSIM at compression ratio $100$ to $0.05$. G-HBE passes zfp at compression ratio $95$ on the volumes and $6$ on the series, and SZ3 at $15$ in 4D.

Looking ahead, a direction we find particularly promising is the compression of neural networks, where both the stored parameters and the representations they produce carry the kind of structure G-HBE is built to expose. The dense weight matrices of fully connected layers have been reshaped into higher-order tensors and held in the tensor-train format, which is the MPS used here under another name, reducing the overall parameter count of the networks \cite{novikov2015tensorizing}. Removing the higher-order components of the weight matrices of a trained language model has since been found to leave its behaviour intact and at times to improve it \cite{sharma2024laser}, while the deep features a network produces occupy a subspace of low effective rank \cite{huh2023lowrank}. Parameters and activations are therefore both candidates for this treatment. What G-HBE would contribute is its indexing. A weight matrix or an activation tensor whose dimensions are not powers of two is usually padded or factorized by hand before it can be written as a tensor network, and the balanced prime-factor hierarchy removes that step. Whether a block construction that suits medical images also suits learned parameters is an open question, and one we think worth asking.

\section*{Acknowledgments}
We thank Bernhard Jobst and Frank Pollmann for helpful discussions in the early stages of this project.
This work has been supported by the Munich Quantum Valley, which is supported by the Bavarian state government with funds from the Hightech Agenda Bayern Plus. Additionally, the authors have received funding from the European Research Council (ERC) under the European Union’s Horizon 2020 research and innovation program (grant agreement No.\ 101001318) and the Deutsche Forschungsgemeinschaft (DFG, German Research Foundation) under Germany’s Excellence Strategy (EXC-2111-390814868).
This project was part of the Quantum Entrepreneurship Lab at the Technical University of Munich (TUM), led by a collaboration between PushQuantum e.V. and TUM Venture Labs Quantum/Semicon.

\clearpage
\bibliography{refs}

\clearpage
\onecolumngrid
\raggedbottom
\newcommand{\algwidth}{0.78\textwidth}
\appendix
\section{Variational MPS compression}
\label{app:variational}

\subsection{Scheme}
\label{sec:variational}

Sequential SVD truncation is optimal at each bond taken on its own. Every truncation acts on a state that the preceding truncations have already modified, and no bond is revisited once it has been fixed, so the resulting MPS need not be the best rank-constrained approximation of the original state. We also run a variational scheme in which every tensor of the compressed state is a free parameter of one objective. The construction is single-site DMRG in which the overlap with $\ket{\psi}$ replaces the energy. We initialize by SVD-truncating every bond to a common cap $\chi_{\max}$ and run eight sweeps. The local updates, the environment recurrences and the sweep listing follow below.

The two schemes also allocate bond dimension differently. The cutoff $r$ of \cref{eq:rsum2} lets each bond take its own $\chi'_\ell$, whereas the variational run uses one cap $\chi_{\max}$ on every bond. We ran it to test whether revisiting the bonds under that uniform cap raises SSIM above sequential SVD at the same on-disk compression ratio (\cref{sec:variational_results}).

Let $\ket{\psi}$ denote the exact MPS with tensors $M^{(\ell)}_{q_\ell, a_{\ell-1}, a_\ell}$ and bond dimensions $\chi_\ell$, and let $\ket{\tilde\psi}$ denote the compressed state with tensors $\tilde M^{(\ell)}_{q_\ell, \tilde a_{\ell-1}, \tilde a_\ell}$ whose bonds are capped at $\tilde\chi_\ell \leq \chi_{\max}$. We seek the $\ket{\tilde\psi}$ that maximizes the normalized overlap
\begin{equation}
    \label{eq:variational}
    \mathcal{F}\big(\ket{\tilde\psi}\big) \;=\; \frac{\big| \braket{\tilde\psi}{\psi} \big|}{\sqrt{\braket{\tilde\psi}{\tilde\psi}}} ,
\end{equation}
which is equivalent to minimizing the Frobenius distance $\norm{\ket{\psi} - \ket{\tilde\psi}}$ at fixed norm. Up to the factor $\lVert\psi\rVert$, which is constant under the optimization, $\mathcal{F}$ is the square root of the fidelity $F$ of \cref{eq:fidelity}. Overlaps quoted in this appendix are unsquared; every value called a fidelity is squared. Optimizing all tensors simultaneously is a non-convex problem, but the objective is quadratic in any \emph{single} tensor when the others are held fixed. This suggests the alternating scheme used in variational MPS compression \cite{Schollw_ck_2011}, in which we sweep back and forth along the MPS and at each step solve exactly for one tensor. The construction is that of single-site DMRG, with the target state $\ket{\psi}$ playing the role otherwise taken by a Hamiltonian.

To express the local problem we contract everything to the left and to the right of site $\ell$ into two environment matrices. These are built recursively from the ends of the MPS,
\begin{align}
    \label{eq:environments}
    L^{(\ell)}_{\tilde a_\ell, a_\ell} &= \sum_{q_\ell, \tilde a_{\ell-1}, a_{\ell-1}} \tilde M^{(\ell)}_{q_\ell, \tilde a_{\ell-1}, \tilde a_\ell} \, L^{(\ell-1)}_{\tilde a_{\ell-1}, a_{\ell-1}} \, M^{(\ell)}_{q_\ell, a_{\ell-1}, a_\ell} , \nonumber \\
    R^{(\ell-1)}_{\tilde a_{\ell-1}, a_{\ell-1}} &= \sum_{q_\ell, \tilde a_\ell, a_\ell} \tilde M^{(\ell)}_{q_\ell, \tilde a_{\ell-1}, \tilde a_\ell} \, M^{(\ell)}_{q_\ell, a_{\ell-1}, a_\ell} \, R^{(\ell)}_{\tilde a_\ell, a_\ell} ,
\end{align}
with the boundary conditions $L^{(0)} = R^{(\tilde n)} = 1$. No complex conjugation appears because the G-HBE amplitudes, and hence all MPS tensors, are real. Contracting the exact tensor at site $\ell$ against both environments gives
\begin{equation}
    \label{eq:local_optimum}
    W^{(\ell)}_{q_\ell, \tilde a_{\ell-1}, \tilde a_\ell} = \sum_{a_{\ell-1}, a_\ell} L^{(\ell-1)}_{\tilde a_{\ell-1}, a_{\ell-1}} \, M^{(\ell)}_{q_\ell, a_{\ell-1}, a_\ell} \, R^{(\ell)}_{\tilde a_\ell, a_\ell} ,
\end{equation}
so that, with all other sites fixed and contracted into $L$ and $R$, $\braket{\tilde\psi}{\psi}$ is the single-site inner product $\sum \tilde M^{(\ell)} W^{(\ell)}$. If the remaining tensors are kept in mixed-canonical form, left-canonical to the left of site $\ell$ and right-canonical to its right, the denominator of \cref{eq:variational} reduces to $\norm{\tilde M^{(\ell)}}$, and by the Cauchy--Schwarz inequality the maximizer is $W^{(\ell)}$.
\begin{equation}
    \label{eq:local_update}
    \tilde M^{(\ell)} \;\longleftarrow\; W^{(\ell)} .
\end{equation}
\Cref{eq:local_update} is the maximizer before the QR or LQ step that restores the canonical form.

Each local update is therefore a direct contraction rather than an iterative solve, and it never decreases the overlap, so the sweeps converge monotonically.

\begin{figure}[t]
    \centering
    \includegraphics[width=0.93\textwidth]{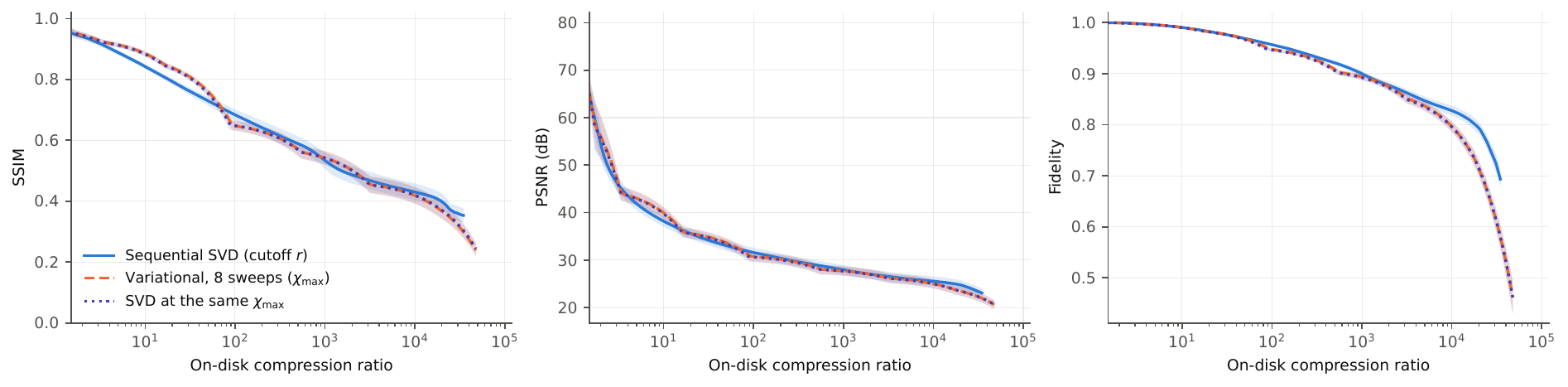}\\[-1pt]
    \includegraphics[width=0.93\textwidth]{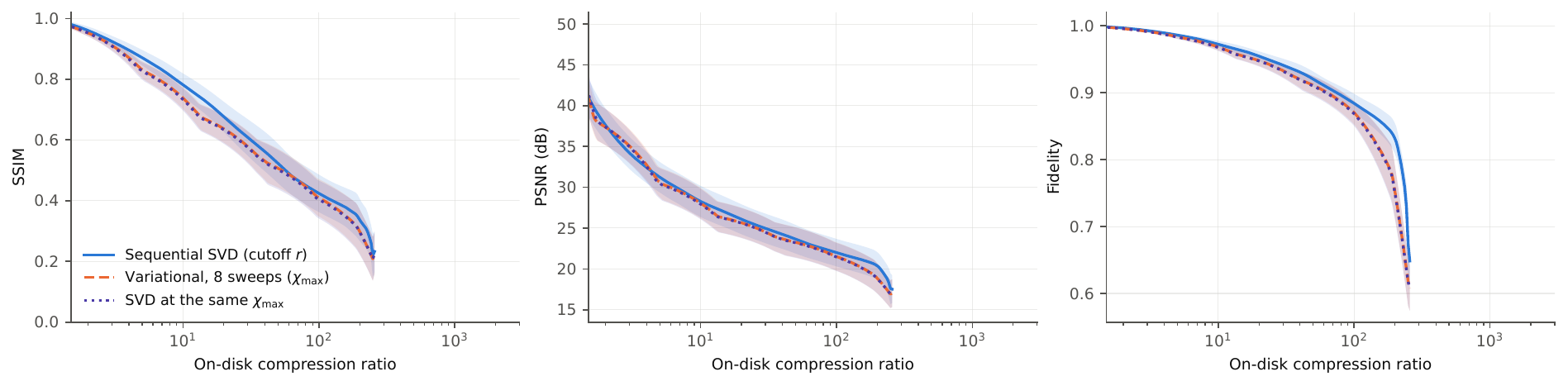}\\[-2pt]
    {\footnotesize Sequential SVD (solid) versus variational (dashed) versus SVD at the same $\chi_{\max}$ (dotted) on MRI volumes (a) and MRI slices (b).}\\[4pt]
    \includegraphics[width=0.93\textwidth]{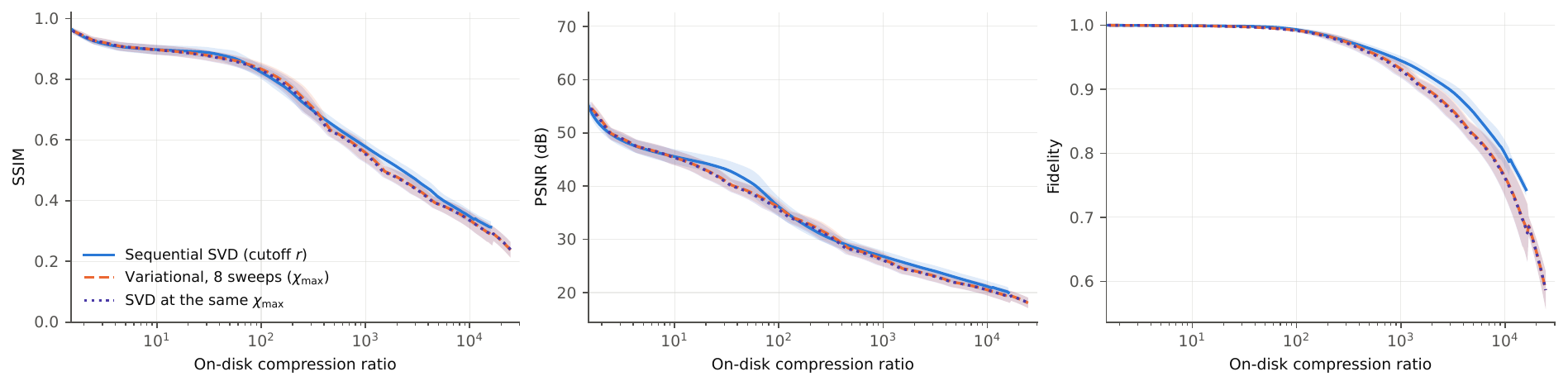}\\[-2pt]
    {\footnotesize (c) Same comparison on the 4D fMRI series.}
    \caption{Sequential SVD truncation (solid) against the variational scheme (dashed), with sequential SVD held at the same bond cap $\chi_{\max}$ as a third line (dotted), on the same data as \cref{fig:rate_curves}. Each curve is plotted against its own achieved on-disk compression ratio and interpolated onto a common compression-ratio grid. Lines are means and bands are one standard deviation.}
    \label{fig:var_curves}
\end{figure}

Maintaining the canonical form is what makes this valid at every site. After updating site $\ell$ in a left-to-right sweep, we reshape $W^{(\ell)}$ into a matrix of dimension $(Q_\ell \tilde\chi_{\ell-1}) \times \tilde\chi_\ell$ and take its QR decomposition. The orthogonal factor becomes the new left-canonical $\tilde M^{(\ell)}$ and the triangular factor $T$ is absorbed into $\tilde M^{(\ell+1)}$, shifting the orthogonality center one site to the right. The right-to-left sweep proceeds symmetrically with an LQ decomposition. The environment is advanced by one step of \cref{eq:environments} immediately after each update, so no environment is ever rebuilt from scratch and the cost of a full sweep is linear in the number of sites, $\mathcal{O}\big(\tilde n \, Q_{\max} \tilde\chi \chi (\chi + \tilde\chi)\big)$, where $Q_{\max}=\max_\ell Q_\ell$.

We initialize $\ket{\tilde\psi}$ by SVD-truncating every bond of $\ket{\psi}$ to $\chi_{\max}$ and then run eight full (left-plus-right) sweeps, \cref{alg:variational}.

\begin{algorithm}[H]
\caption{Variational MPS Compression}
\label{alg:variational}
\begin{center}\begin{minipage}{\algwidth}
\begin{algorithmic}[1]
\State \textbf{Input:} Exact MPS \(\{M^{(\ell)}\}\), target bond dimension \(\chi_{\max}\), sweep count \(N_{\text{sweeps}}\)
\State \textbf{Initialization:}
\State \(\{\tilde M^{(\ell)}\} \gets\) SVD-truncate every bond of \(\{M^{(\ell)}\}\) to \(\chi_{\max}\)
\State \textbf{Sweeping:}
\State Bring \(\{\tilde M^{(\ell)}\}\) to right-canonical form and build all \(R^{(\ell)}\)
\For{\(\text{sweep} = 1\) to \(N_{\text{sweeps}}\)}
    \For{\(\ell = 1\) to \(\tilde n - 1\)} \Comment{left-to-right}
        \State \(W^{(\ell)} \gets\) contract \(L^{(\ell-1)}\), \(M^{(\ell)}\), \(R^{(\ell)}\) via \cref{eq:local_optimum}
        \State \(\tilde M^{(\ell)}, T \gets \mathrm{QR}(W^{(\ell)})\); absorb \(T\) into \(\tilde M^{(\ell+1)}\)
        \State Advance \(L^{(\ell)}\) via \cref{eq:environments}
    \EndFor
    \For{\(\ell = \tilde n\) down to \(2\)} \Comment{right-to-left}
        \State \(W^{(\ell)} \gets\) contract \(L^{(\ell-1)}\), \(M^{(\ell)}\), \(R^{(\ell)}\) via \cref{eq:local_optimum}
        \State \(\tilde M^{(\ell)}, T \gets \mathrm{LQ}(W^{(\ell)})\); absorb \(T\) into \(\tilde M^{(\ell-1)}\)
        \State Advance \(R^{(\ell-1)}\) via \cref{eq:environments}
    \EndFor
\EndFor
\State \textbf{Return:} Compressed MPS \(\{\tilde M^{(\ell)}\}\) with bonds capped at \(\chi_{\max}\)
\end{algorithmic}
\end{minipage}\end{center}
\end{algorithm}

\subsection{Comparison with sequential truncation}
\label{sec:variational_results}

\Cref{fig:var_curves} collects this comparison. Its rows (a) to (c) compare sequential SVD (solid) with the variational run (dashed), each curve plotted against its own achieved on-disk compression ratio and interpolated onto a common compression-ratio grid. Mean SSIM over the swept compression ratios differs by $0.01$ to $0.03$. The variational run is ahead by up to $0.05$ SSIM on the MRI volumes near compression ratio $27$, and lower by up to $0.06$ on the slices near compression ratio $14$ and by up to $0.04$ on the fMRI at high compression ratio. Fidelity is lower for the variational run ($0.58$ against $0.69$ at the last compression ratio of the SVD run on the MRI volumes, and $0.46$ where the variational sweep continues to larger compression ratios).

The two schemes do not allocate bond dimension in the same way. A relative cutoff $r$ picks a separate $\chi'_\ell$ at each bond; the variational run uses one cap $\chi_{\max}$ on every bond. This accounts for the absence of a consistent gain. A variational update with non-uniform, data-dependent bonds is left open. Sequential SVD truncated to the same cap $\chi_{\max}$ is the initial state of the sweeps, so comparing it with the variational result isolates what the sweeps add. The comparison is the dotted line in all three rows. Across the three datasets the eight sweeps move mean SSIM by less than $0.005$ on average and by at most ${\approx}0.01$ anywhere on the compression-ratio axis, so the variational behavior is set by the uniform cap rather than by the optimization. The sweeps are also not free. Eight of them cost about a quarter of the truncation they refine on the 2D slices and about $1.2$ times it on the 3D volumes, so on volumes the variational route roughly doubles the time to compress, in exchange for a median gain in overlap of $3\times10^{-4}$.

\subsection{Initialization}
\label{sec:variational_init}

The sweeps start from the SVD-truncated state rather than from a random one, which is the standard choice for variational MPS compression. Reference~\cite{Schollw_ck_2011} records that the variational scheme is optimal but slow when the starting point is chosen at random, and that supplying a good trial state such as the SVD result speeds it up considerably, while noting that a non-optimal compression can still be reached. We therefore verified the choice on our own data rather than relying on it, running the same sweeps from random tensors of identical shape with several independent seeds and a larger sweep budget. Across $240$ configurations, $42$ slices and six volumes at five bond dimensions each with five seeds per configuration and $30$ sweeps per run, the random starts reach the same overlap as the SVD start. The median difference is below $10^{-8}$, the largest deficit is $2\times10^{-5}$ and the largest advantage $3\times10^{-4}$, two orders of magnitude below the differences \cref{fig:var_curves} resolves. What the SVD start supplies is speed. It comes within $10^{-4}$ of its converged value in two sweeps, where a random start needs nine to ten. The initial state accelerates the optimization without selecting which optimum it reaches. The same runs show that eight sweeps leave $13$ of the $240$ configurations more than $10^{-4}$ from their own converged value, so the sweep count of \cref{alg:variational} is not everywhere converged, by an amount far below what the rate-distortion curves resolve.

\section{Quantization error under truncation}
\label{app:quant}

\begin{figure}[h]
    \centering
    \includegraphics[width=\textwidth]{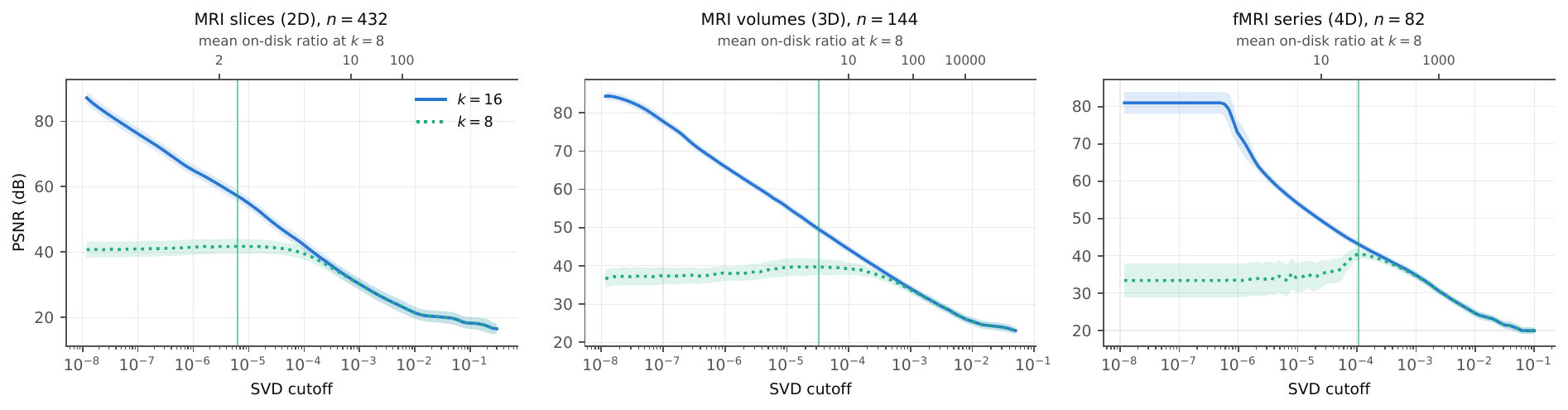}
    \caption{Reconstruction PSNR against the SVD cutoff at $k=16$ and $k=8$ for the 432 MRI slices (2D), 144 MRI volumes (3D) and 82 fMRI series (4D) of \cref{fig:bit_comparison}. Both depths use the same cutoff, and hence the same bond dimensions, at every point. The top axis gives the mean on-disk compression ratio of the $k=8$ run. The vertical line marks the $k=8$ peak. Lines are means and bands one standard deviation.}
    \label{fig:psnr_k16_k8}
\end{figure}

Rounding the MPS tensors to $k$ bits adds an error that is spread almost uniformly over the tensor entries, and hence over all singular directions, whereas the data is concentrated in the leading ones. Truncating the small singular values therefore removes most of the rounding error and little of the signal. Truncation precedes quantization at every point of the sweep, so the discarded directions are never stored and never rounded; the comparison is between two separate compressions of the same array. \Cref{fig:psnr_k16_k8} shows the consequence on the sweeps of \cref{fig:bit_comparison} at equal truncation, that is at the same SVD cutoff and hence the same bond dimensions for both depths. At $k=16$ the rounding error is negligible and the PSNR falls monotonically with the cutoff. At $k=8$ the untruncated reconstruction is limited by the rounding error, at $36.6$~dB on the MRI volumes and $33.4$~dB on the fMRI series, and a mild truncation raises it, by $3.2$~dB to a peak at mean compression ratio $7$ on the volumes and by $7.0$~dB to a peak at compression ratio $109$ on the fMRI series. Beyond the peak the truncation error dominates and the two depths are within $1$~dB of each other from compression ratio $32$ and $175$ onward. On the slices the rise is $1.1$~dB, because the truncation error overtakes the rounding error already near compression ratio $2$. The range over which truncation costs little grows with dimension, which is why the rise is visible on the volumes and the series and not on the slices, and why the $k=8$ curves of \cref{fig:bit_comparison} peak instead of starting at their maximum.

\begin{figure}[h]
    \centering
    \includegraphics[width=\textwidth]{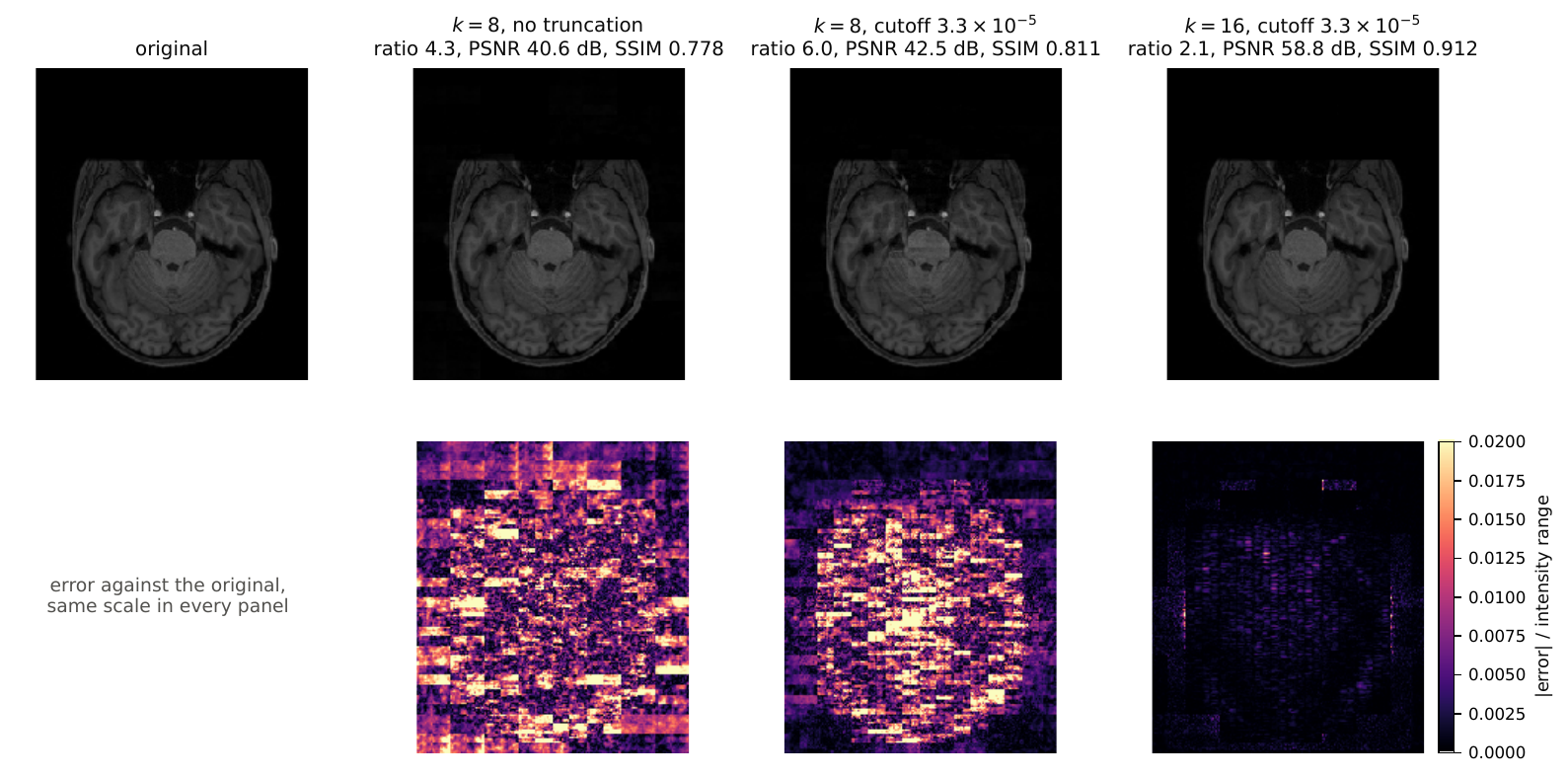}
    \caption{Rounding error and truncation on one MRI volume (the volume and central plane of \cref{fig:volume_slice_comparison}, compressed as a 3D array). Top: the central plane of the original and of three reconstructions, with on-disk compression ratio, PSNR and SSIM of the full volume. Bottom: the absolute error of each reconstruction against the original in the same plane, as a fraction of the intensity range, on one common scale. At $k=8$ without truncation the rounding error is spread over the whole plane. With a mild truncation the rounding error is far smaller and what remains follows the anatomy, and the same truncation at $k=16$ shows that this remaining error is the truncation error.}
    \label{fig:quant_noise}
\end{figure}

\Cref{fig:quant_noise} shows the effect on the volume of \cref{fig:volume_slice_comparison}. Its error maps show, for every voxel $\mathbf{i}$ of the central plane, the absolute error of the reconstruction $g$ against the original $f$ relative to the intensity range of the original,
\begin{equation}
    e(\mathbf{i}) = \frac{\lvert f(\mathbf{i}) - g(\mathbf{i})\rvert}{\max_{\mathbf{j}} f(\mathbf{j}) - \min_{\mathbf{j}} f(\mathbf{j})},
\end{equation}
with $f$ and $g$ as in \cref{sec:metrics}, so that the mean of $e^{2}$ over the volume is the $\mathrm{MSE}$ of the PSNR definition divided by the squared intensity range. Without truncation the 8-bit rounding error covers the whole field of view at a uniform level, including the empty background, in a pattern that follows the block hierarchy of the encoding, and the reconstruction is at $40.6$~dB. At cutoff $3.3\times10^{-5}$ the largest bond dimension drops from $2048$ to $894$, the background error is gone, the remaining error follows the anatomy, and the PSNR rises to $42.5$~dB although the file is smaller. The same cutoff at $k=16$ shows the truncation error alone, at $58.8$~dB.

\end{document}